\documentclass[aps,amsmath,amssymb,nofootinbib,twocolumn]{revtex4}
\usepackage{graphicx}
\usepackage{pgfplots}
\pgfplotsset{compat=1.17}
\usepackage{dcolumn}
\usepackage{color}
\usepackage{scrextend}
\usepackage{subfig}
\usepackage{bm}
\usepackage{amsmath,amssymb,graphicx}
\usepackage{epsfig}
\usepackage{enumerate}
\usepackage{array}
\usepackage{multirow}
\usepackage{tikz}
\usetikzlibrary{arrows.meta,positioning,calc}
\usepackage{ragged2e}
\usepackage{textgreek}
\usepackage[normalem]{ulem}
\usepackage{hyperref}

\newcommand {\ket}[1]{|{#1}\rangle}
\newcommand {\bra}[1]{\langle{#1}|}

\begin{document}
\title{Jump-induced quantum exceptional points\\ in the dissipative Jaynes-Cummings model}
\author{Aritra Ghosh\footnote{aritraghosh500@gmail.com}$^1$ and Adam Miranowicz$^{2,3}$}
\affiliation{$^1$Center for Theoretical Physics, Polish Academy of Sciences, Warsaw, Poland\\
$^2$Quantum Information Physics Theory Research Team, Center for Quantum Computing, RIKEN, Wako-shi, Saitama 351-0198, Japan \\
$^3$Institute of Spintronics and Quantum Information, Faculty of Physics, Adam Mickiewicz University, 61-614 Pozna\'n, Poland}
\vskip-2.8cm
\date{\today}
\vskip-0.9cm

\vspace{5mm}
\begin{abstract}
We study exceptional points (EPs) in the dissipative Jaynes-Cummings model, considering both the effective non-Hermitian Hamiltonian governing the conditional no-jump evolution and the Liouvillian governing the unconditional evolution. In particular, we present a distinct class of cross-sector Liouvillian EPs generated solely due to quantum jumps. Using the Gorini-Kossakowski-Sudarshan-Lindblad description for Markovian dissipation, we show that these points arise when quantum jumps couple degenerate decay modes in adjacent excitation-number sectors. At resonance, we observe a fundamental difference between the two types of Liouvillian EPs: (i) the ones inherited from EPs of the no-jump Hamiltonian mark the transition from overdamped to oscillatory excitation exchange within a given excitation sector; by contrast, (ii) the purely jump-induced cross-sector EPs that we identify occur within the overdamped regime and are not associated with the emergence of oscillations. These cross-sector Liouvillian EPs have no counterpart in the no-jump Hamiltonian dynamics within the participating excitation sectors and require no postselection, therefore giving direct signatures of quantum jumps.
\end{abstract}

\maketitle

\section{Introduction}
Recent years have witnessed a great interest in the study of exceptional points (EPs), i.e., non-Hermitian degeneracies at which two or more eigenvalues and eigenvectors coalesce \cite{Kato1966,Berry_2004,Muller_2008,Heiss_2012,Miri2019,Ozdemir2019,Ashida_2020}, with the order of an EP here defined by the size of its largest Jordan block. EPs have been observed experimentally across diverse platforms \cite{Dembowski_2001,Stehmann_2004,Lee_2009,Kim_2016,Sakhdari_2019,Liang_2023,Wu_2025} and have found distinctive applications concerning lasers \cite{Peng_2014,Zhang_2022} and sensors \cite{Chen_2017,Lau_2018,Wiersig_2020,Wiersig_2026}, among others, while hosting nontrivial topological features \cite{Doppler_2016,Xu_2016,Schumer_2022} (see also, \cite{Kunst_2018,Xiao_2020,Bergholtz_2021,Cao_2024,Hajong_2026}). While EPs in non-Hermitian Hamiltonians were explored extensively for several years \cite{Muller_2008,Heiss_2000,Kanki_2017}, there has been a considerable recent interest in EPs of Liouvillian superoperators for open quantum systems \cite{Minganti_2019,Minganti_2020,Arkhipov_2020,Chen_2021,Khandelwal_2021,Zhou_2023,Chimczak_2023,Sun_2024,Abo_2024,Kopciuch_2025,Thapliyal_2025,Perina_2025,Shiralieva_2026,Ghosh_2026a}, including their non-Markovian counterparts \cite{Lin_2025,Zhang_2025}. Since the Liouvillian superoperator describes the time evolution of the density matrix, such Liouvillian EPs can lead to Jordan-block-induced dynamics in the open-system observables \cite{Ashida_2020,Minganti_2019,Pan_2026} and govern dynamical transitions such as the emergence of quantum synchronization \cite{Zhou_PRA_2023,Taberner_2026}.

\vspace{2mm}

For the case of Markovian open systems, the open-system dynamics conditioned on the absence of quantum jumps can be described by an effective non-Hermitian Hamiltonian \cite{Dalibard_1992,Carmichael_1993b,Plenio_1998}. Such a conditioning can be obtained by postselecting trajectories with no quantum jumps during a specified time window \cite{Dalibard_1992,Naghiloo_2019}. When inferred from the absence of detection events, it assumes ideal monitoring of all the relevant loss channels. It has been observed that including quantum jumps in the evolution can have a significant impact on the EP structure \cite{Minganti_2019,Minganti_2020,Chen_2021,Chimczak_2023,Kopciuch_2025,Ghosh_2026a}, drawing a distinction between Hamiltonian exceptional points (HEPs) and Liouvillian exceptional points (LEPs). 

\vspace{2mm}

There have also been several intriguing recent experimental developments that have probed EP physics through quantum-state tomography and state control in superconducting circuits \cite{Naghiloo_2019,Abbasi_2022,Chen_2022}, while single-photon and trapped-ion experiments have explored Liouvillian exceptional dynamics and quantum-jump-induced EPs \cite{Gao_2025,Wu_LEP_2026}. Such results motivate identifying which exceptional features belong to unconditional evolution and which depend on postselection. It is therefore important to distinguish EPs of the conditional non-Hermitian Hamiltonian from those of the full Liouvillian generator.

\vspace{2mm}

The Jaynes-Cummings model provides a powerful description of an atom exchanging excitations with a cavity \cite{Jaynes_1963}, which is central to cavity and circuit quantum electrodynamics \cite{Blais_2004,Haroche_2006,Deppe_2008,Gu_2017,Najer_2019}. With dissipative effects included, an exact description including cavity loss and atomic decay was developed in \cite{Briegel_1993}, while a general solution method was later developed for models whose internal interactions preserve the total excitation number and whose surroundings do not add excitations \cite{Torres_2014}, including the model we will consider in Sec. \ref{model_sec}. Because the excitation exchange in the Jaynes-Cummings model preserves the total number of excitations, its states can be arranged in invariant sectors according to the excitation number. HEPs in the Jaynes-Cummings and closely related models have been studied in several settings \cite{Bagarello_2016,Xu_2019,Wu_2026,Das_2026,RodriguezLara_2026}, while EPs of the complete averaged evolution have also been studied in the quantum Rabi model and its Jaynes-Cummings limit with cavity loss \cite{Ou_2021}. In contrast to the latter work, we show that the inclusion of qubit-relaxation jumps enables jump-induced LEPs connecting decay modes in distinct excitation sectors, even when the participating no-jump Hamiltonian blocks remain diagonalizable. Atom-cavity and superconducting-circuit experiments provide physical settings for investigating these effects \cite{Hood_1998,Wallraff_2004,Yurgens_2024,Chakram_2021,Somoroff_2023,Place_2021,Wang_2021,Han_2023,Han_2025,Renger_2026}, while Jaynes-Cummings-type interactions have also been implemented in trapped-ion setups \cite{Leibfried_2003,VanHorne_2020}.

\vspace{2mm}

However, although each excitation sector of the Jaynes-Cummings model evolves internally between quantum jumps, a jump that removes one excitation naturally moves the system to the next lower excitation-number sector. This motivates asking whether quantum jumps can generate new kinds of LEPs in the Jaynes-Cummings model even when the conditional no-jump Hamiltonian may not show any signature of an EP. 

\vspace{2mm}

In this work, we identify a family of cross-sector LEPs in the Jaynes-Cummings model, originating exclusively due to quantum jumps and which have no counterpart in the postselected or no-jump Hamiltonian evolution within the participating excitation sectors. As motivated in the preceding paragraph, these are the EPs that arise when quantum jumps connect modes in adjacent excitation sectors whose Liouvillian eigenvalues coincide. Thus this family of EPs provides us with direct signatures of quantum jumps.

\vspace{2mm}

We now present the organization of the paper. Sec. \ref{model_sec} introduces the model, including our conventions and the jump operators. Sec. \ref{HEP_sec} then examines the conditional no-jump evolution, described by an effective non-Hermitian Hamiltonian, thereby leading to the familiar HEPs. In Sec. \ref{Liouvillian_sec} we study the full Liouvillian structure and show that each HEP induces a Liouvillian defect at the same parameter value. However, this does not exhaust the exceptional structure of the Liouvillian and in Sec. \ref{crossrung_sec} we present a family of jump-induced LEPs which have no Hamiltonian counterpart within the participating excitation sectors and originate purely due to the presence of quantum jumps. The paper is concluded in Sec. \ref{conc_sec}. Some supporting technical calculations are relegated to the Appendix \ref{appA}.

\section{Theoretical model}\label{model_sec}

\begin{figure}
\centering
\includegraphics[width=0.8\linewidth]{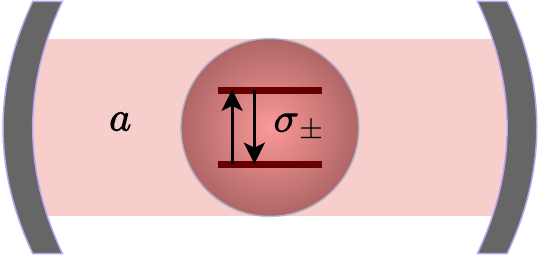}
\caption{\justifying{Schematic of a qubit placed inside an optical cavity, where the intracavity mode $a$ couples with the qubit, whose raising and lowering operators are $\sigma_\pm$. When dissipation is included (not shown explicitly), we assume separate damping channels for the qubit and the cavity mode. This description, based on the Jaynes-Cummings model, is valid in the weak- and strong-coupling regimes, but not in the ultrastrong-coupling regime.}}
\label{fig1}
\end{figure}

We set $\hbar=1$ and consider the Jaynes-Cummings model describing excitation-conserving interactions between a qubit and a cavity mode, as shown in Fig. \ref{fig1}. The coherent dynamics is described by the well-known Jaynes-Cummings Hamiltonian \cite{Jaynes_1963,Blais_2004,Haroche_2006,Deppe_2008,Gu_2017,Najer_2019}
\begin{equation}
H_{\rm JC}
=
\omega_c a^\dagger a+\omega_q \sigma_+\sigma_-
+
g\left(a^\dagger\sigma_-+a\sigma_+\right),
\end{equation}
where $[a,a^\dagger]=1$, $g\geq0$ by phase choice, and the spin operators are expressed as
\begin{equation}
\sigma_+=\ket{e}\bra{g},
\quad \quad
\sigma_-=\ket{g}\bra{e},
\quad \quad
\sigma_+\sigma_-=\ket{e}\bra{e},
\end{equation}
for the two states $\ket{g}$ and $\ket{e}$ of the qubit\footnote{The notations $\ket{g}$ for the lower qubit state and $g$ for the cavity-qubit coupling should not be confused with each other.}. The Hamiltonian conserves the total excitation operator $\hat N=a^\dagger a+\sigma_+\sigma_-$, so that $[H_{\rm JC},\hat N]=0$. The Hilbert space thus decomposes into the one-dimensional vacuum sector spanned by $\ket{0,g}$ and the two-dimensional fixed-excitation-number sectors spanned by $\{\ket{n,g},\ket{n-1,e}\}$, where $n=1,2,3,\ldots$ is the total excitation number. These fixed-excitation-number sectors form the Jaynes-Cummings ladder. We refer to the sector with total excitation number $n$ as the $n$th ``rung''.

\vspace{2mm}

To include dissipation, we work with a zero-temperature Markovian model containing cavity photon loss at a nonnegative rate $\kappa$ and qubit energy relaxation at a nonnegative rate $\gamma$. We assume that the reservoir correlation times are very short compared to the timescales of excitation exchange and relaxation in the occupied excitation sectors \cite{Breuer_2002}, and we further assume that the reservoir spectra are approximately constant over the corresponding transition frequencies. The corresponding quantum jumps describe single-particle losses into the environment, as modeled by the jump operators
\begin{equation}
C_\kappa=\sqrt{\kappa}a,
\quad \quad
C_\gamma=\sqrt{\gamma}\sigma_-,
\label{jump-operators}
\end{equation}
so the time evolution of the density matrix is given by the Gorini-Kossakowski-Sudarshan-Lindblad (GKSL) equation \cite{Gorini_1976,Lindblad_1976}
\begin{equation}
\frac{d\rho}{dt}=-i[H_{\rm JC},\rho]
+\kappa\mathcal{D}[a]\rho
+\gamma\mathcal{D}[\sigma_-]\rho,
\end{equation}with the dissipator $\mathcal{D}[C]\rho=C\rho C^\dagger-\frac{1}{2}\{C^\dagger C,\rho\}$. We focus on excitation sectors labeled by $n$ with $g\sqrt{n},\kappa,\gamma\ll\omega_c,\omega_q$ and assume independent, broadband, zero-temperature reservoirs with negligible additional dephasing, for which the standard local GKSL terms $\kappa\mathcal{D}[a]$ and $\gamma\mathcal{D}[\sigma_-]$ provide an appropriate Markovian description when the light-matter coupling and detuning are comparable to or smaller than the relevant relaxation rates and the dressed-state transitions are not individually resolved \cite{Trushechkin_2021}. This form can also remain valid in the conventional strong-coupling regime if the reservoir spectra are approximately flat over the relevant dressed-state transition frequencies and the Lamb shifts are negligible. We exclude the ultrastrong-coupling regime, where the dissipative terms must generally be constructed using the dressed eigenstates of the interacting system \cite{Beaudoin_2011,Ridolfo_2012,Kockum_2019}. 

\vspace{2mm}

Expressing the master equation as $\dot\rho=\mathcal{L}(\rho)$, where $\mathcal{L}$ is the Liouvillian superoperator, one can write the convenient form
\begin{equation}
\mathcal{L}(\rho)
=
-i\left(H_{\rm eff}\rho-\rho H_{\rm eff}^\dagger\right)
+
\sum_{\mu=\kappa,\gamma}C_\mu\rho C_\mu^\dagger,
\label{Liouvillian_general}
\end{equation}
where the effective non-Hermitian Hamiltonian is
$H_{\rm eff}=H_{\rm JC}-\frac{i}{2}\sum_{\mu=\kappa,\gamma}C_\mu^\dagger C_\mu$ \cite{Dalibard_1992},
explicitly giving
\begin{equation}
H_{\rm eff}
=
H_{\rm JC}
-\frac{i}{2}\left(
\kappa a^\dagger a+\gamma\sigma_+\sigma_-
\right).
\label{H_eff}
\end{equation}
The decomposition in Eq. (\ref{Liouvillian_general}) expresses the Liouvillian as the sum of the no-jump contribution and the quantum-jump terms \cite{Minganti_2019,Minganti_2020,Ghosh_2026b}. The effective Hamiltonian $H_{\rm eff}$ generates the evolution of an unnormalized state conditioned on the absence of quantum jumps \cite{Dalibard_1992}. That is, for a normalized initial state, its squared norm as a function of time is the survival probability that no jump has occurred up to that time.

\section{Exceptional points in the conditional no-jump evolution}\label{HEP_sec}

For the sake of completeness, we first briefly describe EPs in the conditional no-jump evolution \cite{Ou_2021,RodriguezLara_2026}. The unnormalized no-jump state evolves as \cite{Dalibard_1992}
\begin{equation}
\frac{d}{dt}\ket{\psi(t)}
=
-iH_{\rm eff}\ket{\psi(t)},
\end{equation}
and $[H_{\rm eff},\hat N]=0$, because both $a^\dagger a$ and $\sigma_+\sigma_-$ commute with $\hat N$. The no-jump evolution therefore preserves the Jaynes-Cummings excitation sectors, allowing the problem to be analyzed in independent two-dimensional blocks. This block structure makes the problem a natural testing ground to study EP physics at the level of the non-Hermitian Hamiltonian, where the competition between coherent light-matter exchange and damping can give rise to eigenstate coalescence. For each $n\geq1$, the $n$-excitation Jaynes-Cummings sector is two-dimensional and reads $\mathcal{H}_n=\operatorname{span}\{\ket{n,g},\ket{n-1,e}\}$, which needs to be supplemented by the singlet ground state with zero excitations, i.e., $\ket{0,g}$. In the ordered basis $\ket{1_n}=\ket{n,g}$ and $\ket{2_n}=\ket{n-1,e}$, the effective Hamiltonian block assumes the following matrix representation:
\begin{equation}
H_{\rm eff}^{(n)}
=
\begin{pmatrix}
n\omega_c-\frac{i}{2}n\kappa
&
g\sqrt{n}\\[4pt]
g\sqrt{n}
&
(n-1)\omega_c+\omega_q
-\frac{i}{2}\left[(n-1)\kappa+\gamma\right]
\end{pmatrix},
\label{Hn_matrix}
\end{equation}
and a direct calculation reveals the eigenvalues
\begin{equation}
\varepsilon_{n,\pm}
=
\frac{(2n-1)\omega_c+\omega_q}{2}
-\frac{i}{4}\left[(2n-1)\kappa+\gamma\right]
\pm\frac{1}{2}\sqrt{D_n},
\label{Ham_eig}
\end{equation}
with the discriminant
$D_n=4ng^2+\left[\Delta-\frac{i}{2}(\kappa-\gamma)\right]^2$,
where $\Delta=\omega_c-\omega_q$ is the detuning. Eigenvalue coalescence requires $D_n=0$, which, for real parameters occurs at
\begin{equation}
\Delta(\kappa-\gamma)=0,
\quad \quad
4ng^2+\Delta^2=\frac{(\kappa-\gamma)^2}{4}.
\end{equation}
For $\kappa\neq\gamma$, eigenvalue coalescence is therefore achieved at resonance $\Delta=0$, and at the coupling value
\begin{equation}
g_{\rm HEP}^{(n)}
=
\frac{|\kappa-\gamma|}{4\sqrt{n}}>0.
\label{HEP-conditions}
\end{equation}
It is a simple task to verify eigenvector coalescence at this point, certifying this as a genuine second-order EP of $H_{\rm eff}^{(n)}$. Thus, on resonance $\omega_c=\omega_q$, the no-jump Hamiltonian $H_{\rm eff}$ in Eq. (\ref{H_eff}) admits a series of second-order EPs, one for each $n$, occurring at the coupling values in Eq. (\ref{HEP-conditions}). The case $\kappa=\gamma$ must be distinguished, since in that case $D_n=4ng^2+\Delta^2$ can vanish only for $g=\Delta=0$, in which case $H_{\rm eff}^{(n)}$ is proportional to the identity matrix and remains diagonalizable. So the latter is a diabolical point, not an EP. Strong-coupling cavity-QED and circuit-QED experiments \cite{Hood_1998,Wallraff_2004} and fast-cavity implementations \cite{Yurgens_2024} demonstrate regimes in which the light-matter coupling $g$ is, respectively, large or small compared to the cavity linewidth.

\section{Liouvillian structure and inherited exceptional points}\label{Liouvillian_sec}

\subsection{Quantum jumps and Liouvillian structure}

To expose the jump structure of the Liouvillian dynamics, let us take two integers $n,m\geq1$ and define
\begin{equation}
\begin{aligned}
\mathcal{V}_{n,m}
=
\operatorname{span}\{&
\ket{n,g}\bra{m,g},
\ket{n,g}\bra{m-1,e},\\
&
\ket{n-1,e}\bra{m,g},
\ket{n-1,e}\bra{m-1,e}\},
\end{aligned}
\end{equation}
which is a four-dimensional operator sector. These are to be supplemented by the edge sectors $\mathcal{V}_{n,0}$, $\mathcal{V}_{0,m}$, and $\mathcal{V}_{0,0}$. Since the no-jump Hamiltonian in Eq. (\ref{H_eff}) preserves the excitation number, these operator sectors are preserved under the no-jump part of the Liouvillian in Eq. (\ref{Liouvillian_general}), which is
\begin{equation}
\mathcal{L}_0\rho
=
-i(H_{\rm eff}\rho-\rho H_{\rm eff}^\dagger),
\end{equation}
and since $H_{\rm eff}$ preserves each excitation rung, $\mathcal{L}_0$ preserves each $\mathcal{V}_{n,m}$. Using the vectorization map
\begin{equation}
\ket{u}\bra{v}
\mapsto
\ket{u}\otimes\ket{v}^{*},
\label{vect_conv}
\end{equation}
the restriction of $\mathcal{L}_0$ to $\mathcal{V}_{n,m}$ is represented by
\begin{equation}
\mathcal{L}_0^{(n,m)}
=
-iH_{\rm eff}^{(n)}\otimes\mathbb{I}
+i\mathbb{I}\otimes H_{\rm eff}^{(m)*}.
\label{L0_nm}
\end{equation}
With the no-jump evolution dictated by the superoperator $\mathcal{L}_0$ in the Liouville space, we now include the jump contributions. The actions of the jump operators in Eq. (\ref{jump-operators}) on an excitation rung follow directly from
\begin{equation}
\begin{aligned}
a\ket{n,g}&=\sqrt{n} \ket{n-1,g},\\
a\ket{n-1,e}&=
\begin{cases}
\sqrt{n-1} \ket{n-2,e},&n\geq2,\\
0,&n=1,
\end{cases}\\
\sigma_-\ket{n-1,e}&=\ket{n-1,g},\quad \quad
\sigma_-\ket{n,g}=0,
\end{aligned}
\end{equation}
meaning that every nonzero jump action lowers the excitation number by one. For $\rho\in\mathcal{V}_{n,m}$ with $n,m\geq1$, one can therefore write $C_\mu\rho C_\mu^\dagger\in\mathcal{V}_{n-1,m-1}$, and when either index reaches zero, the corresponding rung is the ground-state singlet and no further jumps can occur because both the jump operators annihilate $\ket{0,g}$. To formulate the spectral problem in a finite-dimensional invariant space, we define the spaces
\begin{equation}
\mathcal{H}_{\leq N}
=
\mathcal{H}_0\oplus\mathcal{H}_1\oplus\cdots\oplus\mathcal{H}_N,
\quad \quad
\mathfrak{X}_N=\operatorname{End}(\mathcal{H}_{\leq N}),
\label{finite_operator_space}
\end{equation}
where $\mathcal{H}_0=\operatorname{span}\{\ket{0,g}\}$, $\mathcal{H}_n
=\operatorname{span}\{\ket{n,g},\ket{n-1,e}\}$, and $\operatorname{End}(\mathcal{H}_{\leq N})$ denotes all linear operators acting on $\mathcal{H}_{\leq N}$. Thus $\mathfrak{X}_N$ contains populations and coherences, including coherences between different excitation sectors. Since neither $H_{\rm eff}$ nor the jump operators can populate rungs above $N$, one must have $\mathcal{L}(\mathfrak{X}_N)\subseteq\mathfrak{X}_N$. That is, an initial state confined to these rungs evolves entirely within this finite operator space $\mathfrak{X}_N$.  

\vspace{2mm}

We recall that while the no-jump evolution preserves each pair of excitation indices $(n,m)$, every nonzero jump contribution maps $\mathcal{V}_{n,m}$ into $\mathcal{V}_{n-1,m-1}$. As a result, $\mathcal{L}$ preserves the excitation-number difference $k=n-m$, and the finite operator space $\mathfrak{X}_N$ decomposes as
\begin{equation}
\mathfrak{X}_N
=
\bigoplus_{k=-N}^{N}\mathfrak{X}_N^{(k)},
\quad \quad
\mathfrak{X}_N^{(k)}
=
\bigoplus_{\substack{0\leq n,m\leq N\\ n-m=k}}
\mathcal{V}_{n,m},
\end{equation}
where $\mathcal{V}_{0,m}$ is the adjoint of the edge sector $\mathcal{V}_{m,0}=\operatorname{span}\{
\ket{m,g}\bra{0,g},\ket{m-1,e}\bra{0,g}\}$, with $m\geq1$, and $\mathcal{V}_{0,0}=\operatorname{span}\{\ket{0,g}\bra{0,g}\}$. Moreover, due to the downward nature of the jumps, grouping the sectors by $k=n-m$ and ordering them by increasing $n+m$ within each $\mathfrak{X}_N^{(k)}$ makes $\mathcal{L}|_{\mathfrak{X}_N}$ block upper triangular. In particular, for $n,m\geq1$, this ordering places $\mathcal{V}_{n-1,m-1}$ immediately before $\mathcal{V}_{n,m}$ within their common $k$ sector, with $k = (n-1)-(m-1) = n-m$, giving the matrix form
\begin{equation}
\mathcal{L}|_{\mathfrak{X}_N}
=
\begin{pmatrix}
\ddots&*&0&0\\
0&\mathcal{L}_0^{(n-1,m-1)}&*&0\\
0&0&\mathcal{L}_0^{(n,m)}&*\\
0&0&0&\ddots
\end{pmatrix}.
\end{equation}
This upper-triangular structure implies that its spectrum is the union of the spectra of its diagonal blocks, including the algebraic multiplicities. Hereafter, statements about the full Liouvillian spectrum and its Jordan structure refer to these invariant finite-excitation restrictions, which contain the complete evolution of every initial state with a finite maximum excitation number $N$, so that the evolution is purely restricted to the rungs $0 \leq n \leq N$.

\subsection{Inherited LEPs}

We show that the HEPs identified in Sec. \ref{HEP_sec} are also LEPs in the full Liouvillian evolution, i.e., when one explicitly includes quantum jumps. This occurs because the Liouvillian ``inherits'' the defective structure of the conditional no-jump Hamiltonian, and so we call these ``inherited LEPs''. This terminology usage differs from \cite{Thapliyal_2025}, where the term inherited identifies EPs in first-order field-operator dynamics that give rise to singularities in the higher-order moments (see also, \cite{Arkhipov_2020}).

\vspace{2mm}

Resorting to the compact notation $\ket{1_n}=\ket{n,g}$ and $\ket{2_n}=\ket{n-1,e}$ used to express Eq. (\ref{Hn_matrix}), we define the ordered operator basis 
\begin{equation}
\begin{aligned}
 E_{11}=\ket{1_n}\bra{1_n}, \quad \quad E_{12}=\ket{1_n}\bra{2_n},\\
 E_{21}=\ket{2_n}\bra{1_n}, \quad \quad E_{22}=\ket{2_n}\bra{2_n},
\end{aligned}
\label{operator_basis}
\end{equation}
in which the no-jump evolution is $\mathcal{L}_0^{(n,n)}\rho=-i(H_{\rm eff}^{(n)}\rho-\rho H_{\rm eff}^{(n)\dagger})$. Our strategy for deriving the inherited LEPs is two-fold: (i) we show that a HEP in $H_{\rm eff}^{(n)}$ induces an EP in the no-jump superoperator $\mathcal{L}_0^{(n,n)}$ [Eq. (\ref{L0_nm})], and (ii) we then show that including the jump terms in the evolution does not remove this defect from the full Liouvillian $\mathcal{L}|_{\mathfrak{X}_N}$ for any $N\geq n$. 

\vspace{2mm}

We introduce the auxiliary quantities
\begin{equation}
\begin{aligned}
u_n&=g\sqrt{n},\\
f_{n,\pm}
&=-\frac{(2n-1)\kappa+\gamma}{2}\mp i\Delta,\\
\bar f_n&=-[(n-1)\kappa+\gamma].
\end{aligned}
\end{equation}
A direct calculation using Eqs. (\ref{Hn_matrix}) and (\ref{L0_nm}) yields the matrix form of $\mathcal{L}_0^{(n,n)}$ in the operator basis in Eq. (\ref{operator_basis}) to be
\begin{equation}
\mathcal{L}_0^{(n,n)}
=
\begin{pmatrix}
-n\kappa & iu_n & -iu_n & 0\\[4pt]
iu_n & f_{n,+} & 0 & -iu_n\\[4pt]
-iu_n & 0 & f_{n,-} & iu_n\\[4pt]
0 & -iu_n & iu_n & \bar f_n
\end{pmatrix},
\end{equation}
where, due to the sum structure of Eq. (\ref{L0_nm}), the eigenvalues of $\mathcal{L}_0^{(n,n)}$ are
\begin{equation}
\lambda_{\alpha\beta}^{(n,n)}
=
-i\varepsilon_{n,\alpha}
+i\varepsilon_{n,\beta}^{*},
\quad \quad
\alpha,\beta\in\{+,-\},
\label{Liouvillian_eig}
\end{equation}
where $\varepsilon_{n,\pm}$ are the eigenvalues of $H_{\rm eff}^{(n)}$ [Eq. (\ref{Hn_matrix})], given in Eq. (\ref{Ham_eig}). More generally, the eigenvalues of the $(n,m)$ block are
\begin{equation}
\lambda_{\alpha\beta}^{(n,m)}
=
-i\varepsilon_{n,\alpha}
+i\varepsilon_{m,\beta}^{*},
\end{equation}
in exact agreement with \cite{Coane_2026}. Because under the vectorization convention in Eq. (\ref{vect_conv}), the second tensor factor in Eq. (\ref{L0_nm}) is governed by $H_{\rm eff}^{(n)*}$ instead of $H_{\rm eff}^{(n)\dagger}$, if $H_{\rm eff}^{(n)}\ket{r_{n,\alpha}}=\varepsilon_{n,\alpha}\ket{r_{n,\alpha}}$, then $\ket{r_{n,\alpha}}\otimes\ket{r_{n,\beta}}^{*}$ is a right eigenvector of $\mathcal{L}_0^{(n,n)}$, with eigenvalue given in Eq. (\ref{Liouvillian_eig}).

\vspace{2mm}

We can now prove that non-diagonalizability of $H_{\rm eff}^{(n)}$ at the HEP also produces non-diagonalizability of $\mathcal{L}_0^{(n,n)}$. In particular, let us suppose that $H_{\rm eff}^{(n)}$ admits a Jordan-chain structure
\begin{equation}
(H_{\rm eff}^{(n)}-\varepsilon)\ket{r_1}=0,
\quad \quad
(H_{\rm eff}^{(n)}-\varepsilon)\ket{r_2}=\ket{r_1}.
\end{equation}
Then, with $\lambda=-i\varepsilon+i\varepsilon^{*}=2\operatorname{Im}\varepsilon$, we obtain
\begin{equation}
\begin{aligned}
(\mathcal{L}_0^{(n,n)}-\lambda\mathbb{I})
\left(\ket{r_1}\otimes\ket{r_1}^{*}\right)&=0,\\
(\mathcal{L}_0^{(n,n)}-\lambda\mathbb{I})
\left(\ket{r_2}\otimes\ket{r_1}^{*}\right)
&=-i\ket{r_1}\otimes\ket{r_1}^{*},
\end{aligned}
\end{equation}
which immediately indicates that $\mathcal{L}_0^{(n,n)}$ also possesses a nontrivial Jordan chain. The corresponding Jordan structure is nontrivial, which is demonstrated by first defining the operator $Q_n=H_{\rm eff}^{(n)}-\varepsilon\mathbb{I}$. Now because the two-dimensional Hamiltonian block is defective at the HEP, one has $Q_n^2=0$ but $Q_n\neq0$. For
$\lambda=-i\varepsilon+i\varepsilon^*$ and setting $K_n=\mathcal{L}_0^{(n,n)}-\lambda\mathbb{I}$, Eq. (\ref{L0_nm}) gives
\begin{equation}
\begin{aligned}
K_n&=-iQ_n\otimes\mathbb{I}+i\mathbb{I}\otimes Q_n^*,\\
K_n^2&=2Q_n\otimes Q_n^*\neq0,\quad \quad K_n^3=0,
\end{aligned}
\end{equation}
i.e., at the EP, the four-dimensional no-jump Liouvillian block $\mathcal{L}_0^{(n,n)}$ acting on $\mathcal{V}_{n,n}$ is similar to $J_3(2\operatorname{Im}\varepsilon)\oplus
 J_1(2\operatorname{Im}\varepsilon)$, where $J_k(\lambda)$ denotes a $k$-dimensional Jordan block at eigenvalue $\lambda$, thereby realizing a multiblock Jordan structure \cite{Shiralieva_2026}. In particular, the second-order EP in the no-jump Hamiltonian induces a third-order EP in the corresponding no-jump Liouville-space dynamical generator.

\vspace{2mm}

Since we have not yet included quantum jumps, the EP identified above pertains only to the no-jump generator $\mathcal{L}_0^{(n,n)}$. In general, adding quantum jumps can shift or lift the Liouvillian EP associated with a HEP
\cite{Minganti_2019,Minganti_2020}. In the present model, however, the HEPs lead to Liouvillian defects at the same parameter values. In order to show this explicitly, we consider the operator subspace containing only populations and coherences within individual excitation rungs, from the vacuum up to rung $n$, i.e., 
\begin{equation}
\mathfrak{X}_n^{(0)}
=
\mathcal{V}_{0,0}\oplus
\bigoplus_{j=1}^{n}\mathcal{V}_{j,j},
\label{within_rung_space}
\end{equation}
where $\mathcal{V}_{0,0}=\operatorname{span}\{\ket{0,g}\bra{0,g}\}$. Here the superscript $(0)$ indicates zero excitation-number difference between ket and bra, i.e., $\mathfrak{X}_n^{(0)}=\{X\in\mathfrak{X}_n:[\hat N,X]=0\}$, so its operators are block diagonal in the excitation rungs. Writing $\Pi_j$ for the projector onto $\mathcal{H}_j$ and $\rho_j=\Pi_j\rho\Pi_j$ for the unnormalized density-matrix block in rung $j$, any operator $\rho\in\mathfrak{X}_n^{(0)}$ decomposes as $\rho=\sum_{j=0}^{n}\rho_j$, and the GKSL master equation reduces to a one-way cascade down the Jaynes-Cummings ladder as
\begin{equation}
\frac{d\rho_j}{dt}
=
\mathcal{L}_0^{(j,j)}(\rho_j)
+
\mathcal{J}_{j+1\to j}(\rho_{j+1}),
\quad \quad
0\leq j\leq n,
\label{rung_cascade}
\end{equation}
where $\mathcal{J}_{j+1\to j}(\rho_{j+1})=\sum_{\mu=\kappa,\gamma}C_\mu\rho_{j+1}C_\mu^\dagger$, with $\rho_{n+1}=0$ and $\mathcal{L}_0^{(0,0)}=0$. Notably, inter-rung coherences decouple completely from Eq. (\ref{rung_cascade}) because $\mathcal{L}_0$ preserves both the excitation indices and each jump lowers both together. Stacking the rung blocks from the vacuum upward as $(\rho_0,\rho_1,\ldots,\rho_n)^{\mathsf T}$ makes the unidirectional flow visually transparent in the matrix form
\begin{equation}
\mathcal{L}|_{\mathfrak{X}_n^{(0)}}
=
\begin{pmatrix}
0 & \mathcal{J}_{1\to 0} & 0 & \cdots & 0\\
0 & \mathcal{L}_0^{(1,1)} & \mathcal{J}_{2\to 1} & \cdots & 0\\
\vdots & \vdots & \ddots & \ddots & \vdots\\
0 & 0 & \cdots & \mathcal{L}_0^{(n-1,n-1)} & \mathcal{J}_{n\to n-1}\\
0 & 0 & \cdots & 0 & \mathcal{L}_0^{(n,n)}
\end{pmatrix},
\label{cascade_matrix}
\end{equation}
where the no-jump generators $\mathcal{L}_0^{(j,j)}$ sit on the main diagonal, while jump-induced transfers to lower rungs $\mathcal{J}_{j+1\to j}$ occupy the superdiagonal above them. 

\vspace{2mm}

\begin{figure}[btp]
\centering
\makebox[\columnwidth][l]{\textbf{(a)}}\\[-2pt]
\includegraphics[width=\columnwidth]{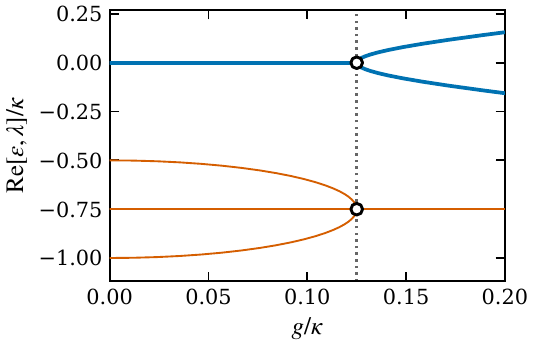}\\[4pt]
\makebox[\columnwidth][l]{\textbf{(b)}}\\[-2pt]
\includegraphics[width=\columnwidth]{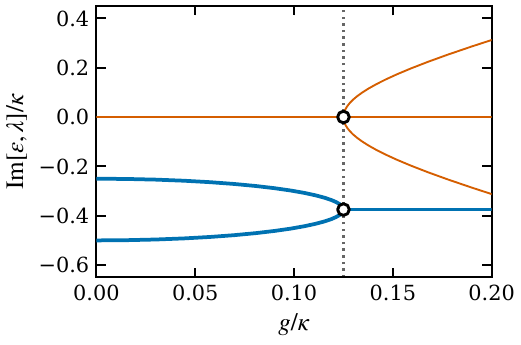}
\caption{\justifying{Inherited exceptional point of the $n=1$ rung at $\Delta=0$ and $\gamma=\kappa/2$, showing the (a) real and (b) imaginary parts of the coalescing eigenvalue branches versus $g/\kappa$. Thick blue curves show} the two eigenvalues $\varepsilon_{1,\pm}$ of $H_{\rm eff}^{(1)}$ (in the rotating frame $\omega_c=\omega_q=0$), and thin orange curves show the three eigenvalue branches of the full Liouvillian on $\mathfrak{X}_1^{(0)}$ that form a $J_3$ block at the EP marked by open circles and the gray dotted line at $g_{\rm HEP}^{(1)}/\kappa=1/8$. The vacuum mode ($\lambda=0$) and eigenvalue from the decoupled $J_1$ mode are not shown.}
\label{fig_inherited_spectra}
\end{figure}

\begin{figure*}[t]
\centering
\begin{tikzpicture}[
    >=Latex,
    font=\small,
    block/.style={
        draw,
        rounded corners=3pt,
        thick,
        minimum width=3.8cm,
        minimum height=1.2cm,
        align=center,
        fill=blue!6
    },
    note/.style={
        draw,
        rounded corners=3pt,
        thick,
        align=left,
        inner sep=4pt,
        fill=yellow!10
    },
    arrow/.style={->, thick}
]

\node[block] (Heff) at (0,0)
{
$H_{\rm eff}^{(n)}$
};

\node[block] (L0) at (5.2,0)
{
$\mathcal{L}_0^{(n,n)}=$\\[2pt]
$
-iH_{\rm eff}^{(n)}\otimes\mathbb{I}
+i\mathbb{I}\otimes H_{\rm eff}^{(n)*}
$
};

\node[block] (Lfull) at (10.4,0)
{
Finite-excitation Liouvillian\\
$\mathcal{L}|_{\mathfrak{X}_N}$, $N\geq n$
};

\draw[arrow] (Heff) -- (L0);
\draw[arrow] (L0) -- (Lfull);

\node[note] (note1) at (5.0,-2.1)
{
If $H_{\rm eff}^{(n)}$ is defective,\\
then $\mathcal{L}_0^{(n,n)}$ is defective.
};

\node[note] (note2) at (10.6,-2.1)
{
A defective diagonal block implies\\
that the full Liouvillian is non-diagonalizable.
};

\draw[->, thick, red!80!black]
([xshift=2mm]note1.north) -- (L0.south);

\draw[->, thick, red!80!black]
([xshift=-2mm]note2.north) -- (Lfull.south);

\end{tikzpicture}
\caption{\justifying{A HEP in $H_{\rm eff}^{(n)}$ makes the no-jump superoperator $\mathcal{L}_0^{(n,n)}$ non-diagonalizable. This superoperator is a diagonal block of the matrix describing relaxation down the excitation ladder in Eq. (\ref{cascade_matrix}). Including quantum jumps adds transfer to lower rungs above the diagonal, which cannot remove the defect of this diagonal block. The inherited LEP therefore persists in the full Liouvillian.}}
\label{fig_IEP}
\end{figure*}
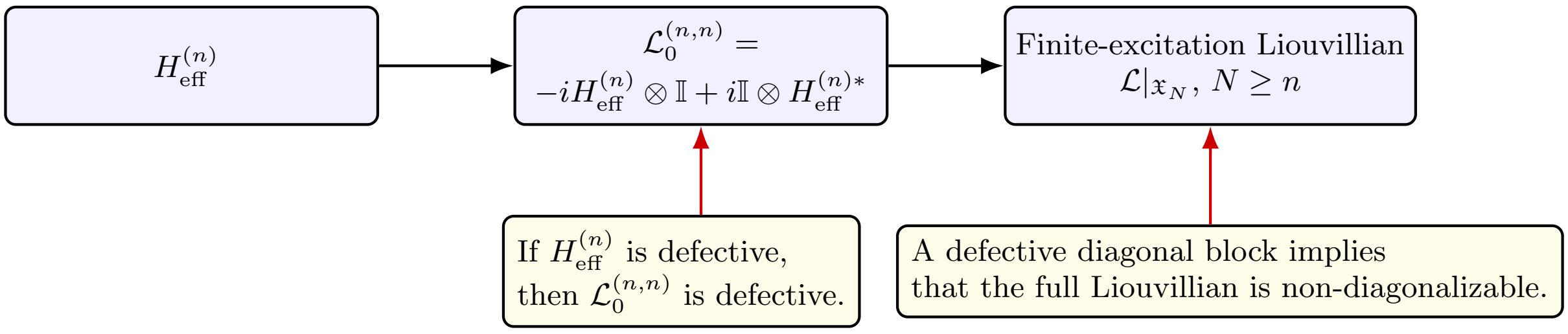

This structure leads to an intriguing feature. For any initial state confined to rungs $\leq n$, the highest block obeys the autonomous equation $\dot\rho_n=\mathcal{L}_0^{(n,n)}(\rho_n)$ with no feedback from lower rungs. Thus at the HEP, the Jordan block of $\mathcal{L}_0^{(n,n)}$ can generate polynomial-in-time dynamics ($t e^{\lambda t}, t^2 e^{\lambda t}$) directly inside $\rho(t)=e^{\mathcal{L} t}\rho(0)$, which a diagonalizable Liouvillian cannot produce. Algebraically, a defective diagonal block forces any containing block-triangular matrix to be non-diagonalizable. Because the global ordering by $k=n-m$ and $n+m$ places $\mathcal{L}_0^{(n,n)}$ on the diagonal of the block upper-triangular matrix $\mathcal{L}|_{\mathfrak{X}_N}$ for every $N\geq n$ (even when higher rungs and inter-rung coherences are included), $\mathcal{L}|_{\mathfrak{X}_N}$ is necessarily non-diagonalizable. Every EP of the conditional Hamiltonian rung is therefore inherited by the full finite-excitation Liouvillian in the presence of quantum jumps. The resulting eigenvalue coalescences are illustrated in Fig. \ref{fig_inherited_spectra} and the inheritance mechanism is summarized in Fig. \ref{fig_IEP}.

\vspace{2mm}

As a consistency check, for resonant coupling with only cavity loss ($\gamma=0$), Eq. (\ref{HEP-conditions}) gives $g_{\rm HEP}^{(1)}=\kappa/4$. In the single-excitation restriction $N=1$, the edge sectors $\mathcal{V}_{1,0}$ and $\mathcal{V}_{0,1}$ each inherit a size-two Jordan block, while $\mathcal{V}_{1,1}$ possesses the structure $J_3(-\kappa/2)\oplus J_1(-\kappa/2)$. This reproduces the two second-order Jordan blocks and the third-order Jordan block encountered in the extended pseudomode descriptions of non-Markovian qubit dynamics \cite{Lin_2025,Zhang_2025}.

\section{Cross-sector exceptional points}\label{crossrung_sec}

We now describe a second mechanism leading to LEPs, with no Hamiltonian analog. To understand the physical reason behind their existence, let us first observe that the no-jump superoperator in Eq. (\ref{L0_nm}) evolves each operator sector independently, but quantum jumps transfer operators into the next lower sector as $\mathcal{V}_{n,m}\rightarrow\mathcal{V}_{n-1,m-1}$, meaning that if decay modes in adjacent rungs have the same eigenvalue, a nonzero jump coupling between them may prevent them from remaining independent eigenoperators, inducing an EP. The full Liouvillian can then become non-diagonalizable even though the no-jump generators within the two rungs remain diagonalizable. We call the resulting degeneracies ``cross-sector LEPs''. Unlike inherited LEPs, these arise from quantum jumps between adjacent rungs, and the no-jump Hamiltonian $H_{\rm eff}$ cannot produce this transfer because it preserves the excitation number.

\vspace{2mm}

Let us take $n\geq2$, so that the lower adjacent rung is not the ground-state singlet\footnote{For $n=1$, the lower operator sector is $\mathcal{V}_{0,0}$, whose only no-jump eigenvalue is zero. At resonance, every eigenvalue of $\mathcal{L}_0^{(1,1)}$ has a strictly negative real part for $g>0$ whenever at least one loss rate is nonzero. Thus no nontrivial coincidence occurs between an eigenvalue of the $n=1$ block and the ground-state eigenvalue.}. Eq. (\ref{rung_cascade}) describes relaxation down the excitation ladder, i.e., each density-matrix block evolves within its own rung and receives contributions from quantum jumps in the rung above. To examine whether this transfer produces an EP, we collect the operator blocks belonging to rungs $n-1$ and $n$. In the ordering
$\mathcal{V}_{n-1,n-1}\oplus\mathcal{V}_{n,n}$,
the matrix describing their no-jump evolution and the jump-induced transfer from rung $n$ to rung $n-1$ is
\begin{equation}
\mathbb{L}_{\rm pair}
=
\begin{pmatrix}
\mathcal{L}_0^{(n-1,n-1)}
&
\mathcal{J}_{n\rightarrow n-1}\\
0
&
\mathcal{L}_0^{(n,n)}
\end{pmatrix},
\label{Lquot}
\end{equation}
where $\mathcal{J}_{n\rightarrow n-1}$ is the restriction of the jump map $\mathcal{J}(\rho) = \sum_{\mu=\kappa,\gamma}C_\mu\rho C_\mu^\dagger$ to operators in rung $n$. A quantum jump from the lower rung $n-1$ transfers excitation to rung $n-2$, outside this pair. The corresponding loss of probability is already included in $\mathcal{L}_0^{(n-1,n-1)}$, so the total probability contained in the pair need not be conserved. Nevertheless, Eq. (\ref{rung_cascade}) gives a closed equation for the projected components $(\rho_{n-1},\rho_n)$ when no rung above $n$ is populated initially, in which case their evolution is generated exactly by $\mathbb{L}_{\rm pair}$ in Eq. (\ref{Lquot}). 

\vspace{2mm}

We now derive the cross-sector LEPs. Our strategy is to first derive in Sec. \ref{explicit_eigenvalue_coalescence}, a parameter condition for cross-sector eigenvalue coincidence between adjacent blocks. Following this, we show in Sec. \ref{EP_assuming_coalescence} that this coalescence corresponds to a Jordan structure of size two when the corresponding quantum-jump matrix element is nonzero. Then for the dissipative Jaynes-Cummings model, we explicitly show in Sec. \ref{matrix_element_sec} that for this coalescence the quantum-jump matrix element is strictly nonzero, thereby ensuring a cross-sector LEP. 

\subsection{Explicit condition for eigenvalue coalescence}\label{explicit_eigenvalue_coalescence}

\begin{figure}
\centering
\makebox[\columnwidth][l]{\textbf{(a)}}\\[-2pt]
\includegraphics[width=\columnwidth]{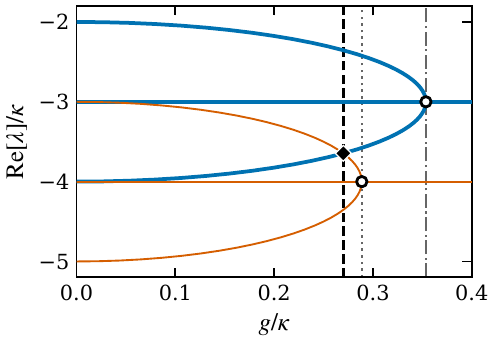}\\[4pt]
\makebox[\columnwidth][l]{\textbf{(b)}}\\[-2pt]
\includegraphics[width=\columnwidth]{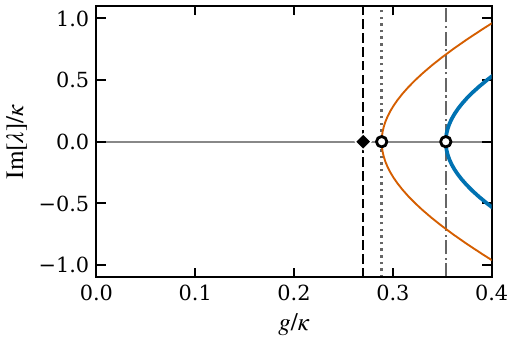}
\caption{\justifying{Inherited and cross-sector LEPs. Resonant ($\Delta=0$) Liouvillian eigenvalue branches for adjacent rungs $n=2$ (thick blue) and $n=3$ (thin orange) at $\gamma=3\kappa$: (a) real parts and (b) imaginary parts. For each rung, the three branches that form $J_3(-\Gamma_n)$ at its inherited LEP are shown ($\Gamma_2=3\kappa$, $\Gamma_3=4\kappa$), with the decoupled $J_1(-\Gamma_n)$ modes omitted. The gray horizontal line in (b) represents the overlapping $\operatorname{Im}[\lambda]=0$ branches. The solid black diamond and dashed line locate the jump-induced cross-sector second-order EP, where $\lambda_{++}^{(3,3)}=\lambda_{--}^{(2,2)}=-(1+\sqrt{7})\kappa\approx -3.646\kappa$ at $g_{\rm LEP}^{(3,2)}/\kappa\approx 0.270$. Open circles mark the inherited LEPs at $g_{\rm HEP}^{(3)}/\kappa=1/(2\sqrt{3})\approx 0.289$ (dotted) and $g_{\rm HEP}^{(2)}/\kappa=1/(2\sqrt{2})\approx 0.354$ (dash-dotted).}}
\label{fig_spectrum}
\end{figure}

An explicit analytical condition for the cross-sector eigenvalue coalescence can be obtained by considering the resonant case $\Delta=0$, so the discriminant in Eq. (\ref{Ham_eig}) is $D_n=4ng^2-(\kappa-\gamma)^2/4$. Assuming that $g>0$ and $D_n,D_{n-1}<0$ and defining
\begin{equation}
\Gamma_n=\frac{(2n-1)\kappa+\gamma}{2},
\quad \quad
t_n=
\sqrt{\frac{(\kappa-\gamma)^2}{4}-4ng^2},
\label{Gamma_t_n}
\end{equation}
the Hamiltonian eigenvalues in Eq. (\ref{Ham_eig}) read
\begin{equation}
\varepsilon_{n,\pm}
=
\frac{(2n-1)\omega_c+\omega_q}{2}
-\frac{i}{2}\Gamma_n
\pm\frac{i}{2}t_n.
\end{equation}
Substituting into Eq. (\ref{Liouvillian_eig}) gives the Liouvillian eigenvalues of the $(n,n)$ block:
\begin{equation}
\begin{aligned}
&\lambda_{++}^{(n,n)}=-\Gamma_n+t_n, \quad \quad \lambda_{--}^{(n,n)}=-\Gamma_n-t_n,\\
&\lambda_{+-}^{(n,n)}=-\Gamma_n,\quad \quad
\lambda_{-+}^{(n,n)}=-\Gamma_n,
\end{aligned}
\end{equation}
already showing an intra-rung non-EP degeneracy $\lambda_{+-}^{(n,n)} = \lambda_{-+}^{(n,n)}$. The lower-rung block has the analogous spectrum, with $\Gamma_{n-1}=\Gamma_n-\kappa$. Since $t_n,t_{n-1}>0$, each Hamiltonian block has two independent eigenvectors. The four operators $\ket{r_{j,\alpha}}\bra{r_{j,\beta}}$
therefore form a complete eigenoperator basis for each no-jump block. In particular, the repeated eigenvalue $-\Gamma_j$ has two independent eigenoperators and does not produce an EP within that block. We select the upper-rung eigenvalue
$\lambda_n=\lambda_{++}^{(n,n)}$
and the lower-rung eigenvalue
$\lambda_{n-1}=\lambda_{--}^{(n-1,n-1)}$.
Requiring them to be equal gives
\begin{equation}
-\Gamma_n+t_n
=
-(\Gamma_n-\kappa)-t_{n-1},
\end{equation}
and hence $t_n+t_{n-1}=\kappa$. More explicitly, the coincidence condition is
\begin{equation}
\sqrt{\frac{(\kappa-\gamma)^2}{4}-4ng^2}
+
\sqrt{\frac{(\kappa-\gamma)^2}{4}-4(n-1)g^2}
=
\kappa.
\label{cross_rung_coalescence}
\end{equation}
Because $t_n,t_{n-1}>0$, each selected eigenvalue differs from all other eigenvalues within its own rung and is therefore simple. Eq. (\ref{cross_rung_coalescence}) makes these two eigenvalues equal across the adjacent rungs, as shown in Fig. \ref{fig_spectrum}. Without quantum jumps, they would still have two independent eigenoperators, one in each rung. With jumps included, we now show below that this leads to an EP, i.e., the matrix in Eq. (\ref{Lquot}) develops a size-two Jordan block. 

\subsection{Jordan structure}
\label{EP_assuming_coalescence}

Let us choose one decay mode in each rung, represented by the right eigenoperators $R_{n-1}$ and $R_n$ satisfying
\begin{equation}
\mathcal{L}_0^{(n-1,n-1)}R_{n-1}
=
\lambda_{n-1}R_{n-1},
\quad \quad
\mathcal{L}_0^{(n,n)}R_n
=
\lambda_nR_n.
\label{pair_decay_modes}
\end{equation}
In this notation, an eigenoperator $R_j$ represents a mode whose no-jump evolution is $e^{\lambda_j t}R_j$. We suppose that both the no-jump blocks are diagonalizable and that $\lambda_n=\lambda_{n-1}=\lambda$, and further assume that $\lambda$ is a simple eigenvalue in each block, i.e., it occurs only once in each block's characteristic polynomial. To extract the jump-induced contribution to the selected lower mode $R_{n-1}$, we introduce its dual operator $L_{n-1}$, called a left eigenoperator, satisfying the adjoint eigenvalue equation \cite{Brody_2014}
\begin{equation}
\bigl(\mathcal{L}_0^{(n-1,n-1)}\bigr)^\dagger L_{n-1}
=\lambda^{*}L_{n-1},\quad \quad
\operatorname{Tr}[L_{n-1}^\dagger R_{n-1}]=1.
\label{left_eigenoperator_relations}
\end{equation}
The adjoint here is defined using the trace inner product of the Liouville space, i.e., the inner product of two operators $A$ and $B$ is $(A,B) = {\rm Tr}[A^\dagger B]$. Now the first relation in Eq. (\ref{left_eigenoperator_relations}) implies
\begin{equation}
\operatorname{Tr}\!\left[
L_{n-1}^\dagger\mathcal{L}_0^{(n-1,n-1)}O
\right]
=
\lambda\operatorname{Tr}[L_{n-1}^\dagger O]
\label{lower_mode_identity}
\end{equation}
for every lower-rung operator $O$. Consequently, the trace $\operatorname{Tr}[L_{n-1}^\dagger O]$
vanishes when $O$ is an eigenoperator with an eigenvalue different from $\lambda$, and equals one when $O=R_{n-1}$. It therefore extracts the coefficient of $R_{n-1}$ in the lower block's eigenoperator expansion.

\vspace{2mm}

We now seek an eigenoperator of $\mathbb{L}_{\rm pair}$ with eigenvalue $\lambda$. We denote its lower-rung block as $X\in\mathcal{V}_{n-1,n-1}$ and its upper-rung block as $Y\in\mathcal{V}_{n,n}$, and represent the operator by the column $\binom{X}{Y}$. The eigenvalue equation $\mathbb{L}_{\rm pair}\binom{X}{Y}=\lambda\binom{X}{Y}$, using Eq. (\ref{Lquot}) then gives
\begin{equation}
\mathcal{L}_0^{(n-1,n-1)}X+\mathcal{J}(Y)=\lambda X,\quad \quad
\mathcal{L}_0^{(n,n)}Y=\lambda Y.
\label{pair_eigenoperator_equations}
\end{equation}
Because $\lambda$ is simple in the upper block, the second equation requires $Y=bR_n$ for some scalar $b$. The first equation then asks whether a lower-rung operator $X$ can be found such that
\begin{equation}
\left(\mathcal{L}_0^{(n-1,n-1)}-\lambda\mathbb{I}\right)X
=
-b \mathcal{J}(R_n).
\label{Fredholm_eq}
\end{equation}
Multiplying Eq. (\ref{Fredholm_eq}) by $L_{n-1}^\dagger$ and taking the trace makes its left-hand side zero by Eq. (\ref{lower_mode_identity}). Thus any solution must satisfy
\begin{equation}
bc_n=0,
\quad \quad
c_n=\operatorname{Tr}\!\left[L_{n-1}^\dagger\mathcal{J}(R_n)\right],
\label{cn_def}
\end{equation}
where $c_n$ is what we call the quantum-jump matrix element. When $c_n\neq0$, Eq. (\ref{cn_def}) forces $b=0$ ($Y=0$), so Eq. (\ref{pair_eigenoperator_equations}) leaves $\binom{R_{n-1}}{0}$ as the sole independent eigenoperator at eigenvalue $\lambda$. Because $\mathbb{L}_{\rm pair}$ is block upper triangular and $\lambda$ is simple in each diagonal block, $\lambda$ has algebraic multiplicity $2$ but geometric multiplicity $1$, establishing a second-order EP of $\mathbb{L}_{\rm pair}$. We note that the recursive construction of Liouvillian eigenoperators in \cite{Torres_2014} involves inverse eigenvalue differences, which become singular at cross-sector eigenvalue coincidence, revealing the resulting obstruction to constructing independent eigenoperators when $c_n\neq0$.

\vspace{2mm}

\begin{figure*}[t]
\centering
\begin{tikzpicture}[
    x=1cm,
    y=1cm,
    >=Latex,
    font=\small,
    block/.style={
        draw,
        rounded corners=2pt,
        thick,
        align=center,
        fill=blue!4,
        minimum height=1.05cm,
        text width=4.2cm
    },
    smallnote/.style={
        draw,
        rounded corners=2pt,
        thick,
        align=left,
        fill=yellow!8,
        inner sep=4pt,
        text width=4.3cm
    },
    arrow/.style={->, thick},
    jumparrow/.style={->, thick, red!75!black}
]

\node[block] (Ln) at (0,0.8)
{
$\mathcal{L}_0^{(n,n)}$\\
no-jump evolution within the rung $n$
};

\node[block] (Lnm1) at (0,-1.6)
{
$\mathcal{L}_0^{(n-1,n-1)}$\\
no-jump evolution within the rung $n-1$
};

\draw[jumparrow] (Ln.south)
-- node[right, text=red!75!black]
{$\mathcal{J}_{n\rightarrow n-1}$}
(Lnm1.north);

\node[block, text width=5.2cm] (pair) at (6.3,-0.4)
{
$\displaystyle
\mathbb{L}_{\rm pair}
=
\begin{pmatrix}
\mathcal{L}_0^{(n-1,n-1)}&\mathcal{J}_{n\rightarrow n-1}\\
0&\mathcal{L}_0^{(n,n)}
\end{pmatrix}
$\\[3pt]
matrix for the two adjacent rungs
};

\draw[arrow] (Ln.east)
to[out=8,in=165] (pair.west);

\draw[arrow] (Lnm1.east)
to[out=-8,in=195] (pair.west);

\node[block, text width=4.7cm] (red) at (12.2,-0.4)
{
$\displaystyle
[\mathbb{L}_{\rm res}]
=
\begin{pmatrix}
\lambda&c_n\\
0&\lambda
\end{pmatrix},
\quad c_n\neq0
$\\[3pt]
$\displaystyle
[\mathbb{L}_{\rm res}]\sim J_2(\lambda)
$
};

\draw[arrow] (pair.east) -- (red.west);

\node[smallnote] (coupling) at (6.3,-4.0)
{
\textbf{Jump contribution to the lower mode:}\\
\[
c_n=\operatorname{Tr}\!\left[L_{n-1}^\dagger\mathcal{J}(R_n)\right].
\]
};

\node[smallnote] (ep) at (12.2,-4.0)
{
\textbf{Exceptional point:}\\
If the coalesced eigenvalue $\lambda$ is simple in each rung and $c_n\neq0$, the pair has only one eigenoperator at $\lambda$.
};

\draw[->, thick, red!80!black]
(coupling.north) to[out=90,in=-90] (pair.south);

\draw[->, thick, red!80!black]
(ep.north) to[out=90,in=-90] (red.south);

\end{tikzpicture}
\caption{\justifying{The matrix $\mathbb{L}_{\rm pair}$ in Eq. (\ref{Lquot}) collects the no-jump evolution within two adjacent rungs and the jump-induced transfer from the upper rung into the lower one. We assume that the selected eigenvalue occurs once in each no-jump block and is the same in both, as can be realized by the cross-sector eigenvalue coalescence condition of Eq. (\ref{cross_rung_coalescence}) at $\Delta=0$. When the quantum-jump matrix element $c_n\neq0$, $\mathbb{L}_{\rm pair}$ has only one independent eigenoperator at the doubly degenerate eigenvalue $\lambda$, producing a size-two Jordan block [Eq. (\ref{resonant_Jordan_rep})].}}
\label{fig_CEP}
\end{figure*}
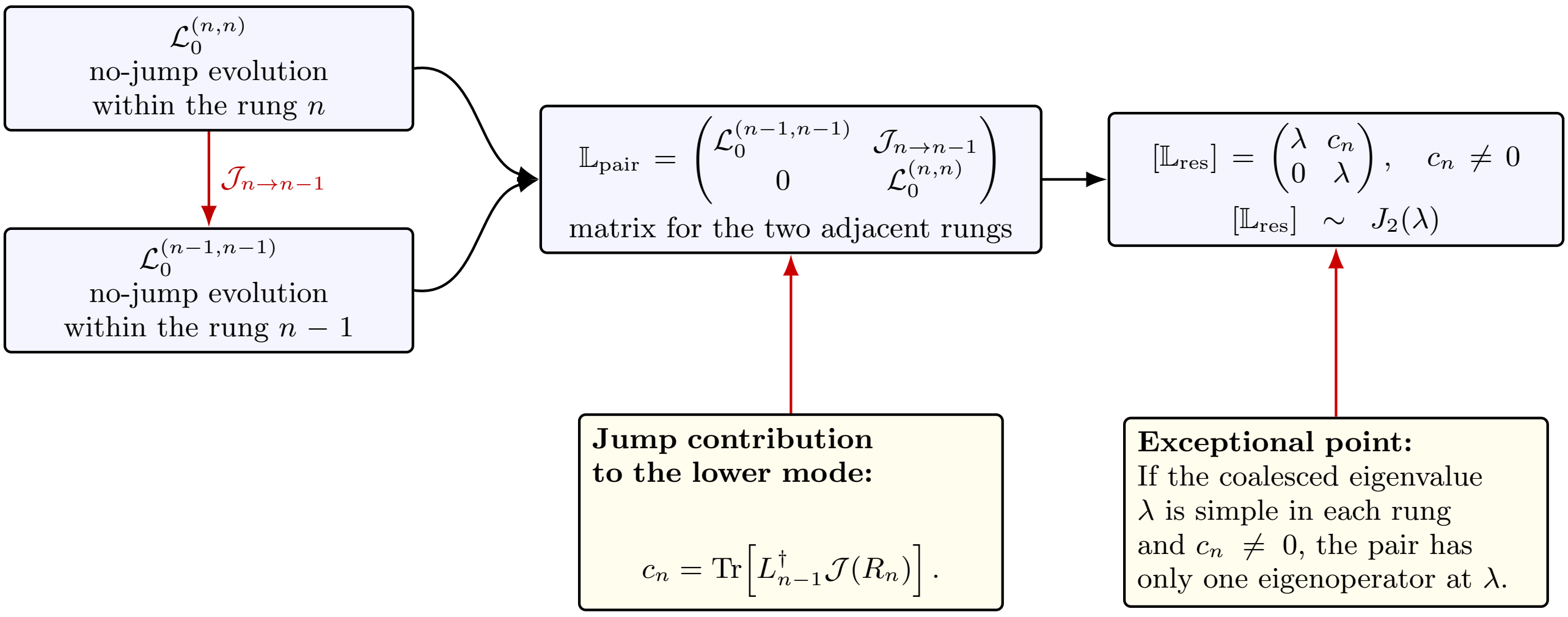

For the sake of completeness, we now exhibit the resulting Jordan-block dynamics explicitly. To this end, let $X(t)\in\mathcal{V}_{n-1,n-1}$ be the operator in rung $n-1$, and let $Y(t)\in\mathcal{V}_{n,n}$ be the operator in rung $n$, as in Eq. (\ref{Lquot}), with initial conditions $X(0)=0$ and $Y(0)=R_n$. Since the upper rung has no input from the lower one, Eq. (\ref{pair_decay_modes}) immediately gives $Y(t)=e^{\lambda t}R_n$. We ask how much of the lower-rung mode $R_{n-1}$ is produced by this evolution. Its amplitude is $x(t)=\operatorname{Tr}[L_{n-1}^\dagger X(t)]$, using the normalization in
Eq. (\ref{left_eigenoperator_relations}). Taking this
trace of the lower-rung equation in Eq. (\ref{Lquot}),
and using Eqs. (\ref{lower_mode_identity}) and
(\ref{cn_def}), gives
\begin{equation}
\dot x(t)=\lambda x(t)+c_ne^{\lambda t},
\quad \quad x(0)=0,
\label{polynomial_dynamics}
\end{equation}
with the solution being $x(t)=c_n t e^{\lambda t}$. This linear time dependence accompanying the exponential whenever $c_n\neq0$ is the dynamical hallmark of the second-order EP \cite{Ashida_2020}. In the matrix form, writing $Y(t)=y(t)R_n$ (with $\dot y=\lambda y$), the coupled evolution of the two resonant mode amplitudes obeys $\frac{d}{dt}\binom{x}{y}=[\mathbb{L}_{\rm res}]\binom{x}{y}$, governed by the $2\times2$ ``resonant'' (res) matrix
\begin{equation}
[\mathbb{L}_{\rm res}]
=
\begin{pmatrix}
\lambda&c_n\\
0&\lambda
\end{pmatrix}
\sim J_2(\lambda),
\label{resonant_Jordan_rep}
\end{equation}
for $c_n\neq0$. The exact mechanism behind the cross-sector LEP is summarized in Fig. \ref{fig_CEP}.

\subsection{Quantum-jump matrix element}\label{matrix_element_sec}

We now demonstrate that the jump matrix element $c_n$ defined in Eq. (\ref{cn_def}) is strictly nonzero, which ensures the existence of a cross-sector LEP. We consider a solution of Eq. (\ref{cross_rung_coalescence}) with $\Delta=0$, $g>0$, $\kappa>0$, $\gamma>0$, and $D_n,D_{n-1}<0$. To this end, we define the right and left Hamiltonian eigenvectors by
\begin{equation}
\begin{aligned}
H_{\rm eff}^{(n)}\ket{r_{n,\alpha}}
&=
\varepsilon_{n,\alpha}\ket{r_{n,\alpha}},\\
\bra{\ell_{n,\alpha}}H_{\rm eff}^{(n)}
&=
\varepsilon_{n,\alpha}\bra{\ell_{n,\alpha}},
\label{Hamiltonian_eigenvector_equations}
\end{aligned}
\end{equation}
with the biorthogonal normalization
$\langle\ell_{n,\alpha}|r_{n,\beta}\rangle=\delta_{\alpha\beta}$
\cite{Brody_2014}. Consistent with the vectorization convention in Eq. (\ref{vect_conv}), the right and left eigenoperators of $\mathcal{L}_0^{(n,n)}$ are
\begin{equation}
R_{\alpha\beta}^{(n)}
=
\ket{r_{n,\alpha}}\bra{r_{n,\beta}},
\quad \quad
L_{\alpha\beta}^{(n)}
=
\ket{\ell_{n,\alpha}}\bra{\ell_{n,\beta}},
\label{correct_eigenoperators}
\end{equation}
satisfying
\begin{equation}
\begin{aligned}
\mathcal{L}_0^{(n,n)}R_{\alpha\beta}^{(n)}
&=
\lambda_{\alpha\beta}^{(n,n)}R_{\alpha\beta}^{(n)},\\
\operatorname{Tr}\!\left[
\bigl(L_{\alpha\beta}^{(n)}\bigr)^\dagger R_{\mu\nu}^{(n)}
\right]
&=
\delta_{\alpha\mu}\delta_{\beta\nu}.
\end{aligned}
\end{equation}
For the coincidence in Eq. (\ref{cross_rung_coalescence}), the selected upper and lower modes, along with the dual of the lower mode are
\begin{equation}
\begin{aligned}
R_n&=\ket{r_{n,+}}\bra{r_{n,+}},\\
R_{n-1}&=\ket{r_{n-1,-}}\bra{r_{n-1,-}},\\
L_{n-1}&=\ket{\ell_{n-1,-}}\bra{\ell_{n-1,-}},
\end{aligned}
\label{selected_cross_rung_modes}
\end{equation}
and substituting them into Eq. (\ref{cn_def}) expresses the jump matrix element as a sum of squared transition amplitudes in the manner
\begin{equation}
c_n
=
\kappa\left|
\langle\ell_{n-1,-}|a|r_{n,+}\rangle
\right|^2
+
\gamma\left|
\langle\ell_{n-1,-}|\sigma_-|r_{n,+}\rangle
\right|^2.
\label{cn_biorth}
\end{equation}
We observe that the two loss channels contribute nonnegative squared amplitudes and therefore cannot cancel. As a result, proving that $c_n \neq 0$ requires us to prove that at least one of the matrix elements involved above is nonzero. Let us argue this for the qubit-relaxation channel. For $g>0$, the coupling between the states $\ket{j,g}$ and $\ket{j-1,e}$ is nonzero for either participating rung $j\in\{n-1,n\}$. If one component of a right eigenvector $\ket{r_{j,\alpha}}$ vanished, say $\langle j,g|r_{j,\alpha}\rangle=0$, the $\ket{j,g}$ component of Eq. (\ref{Hamiltonian_eigenvector_equations}), applied to rung $j$, namely, 
\begin{equation}
(j\omega_c-\frac{i}{2}j\kappa-\varepsilon_{j,\alpha})\langle j,g|r_{j,\alpha}\rangle+g\sqrt{j} \langle j-1,e|r_{j,\alpha}\rangle=0,    
\end{equation}
would force the other component to vanish as well. The same reasoning applies if the other component vanishes and also to a left eigenvector $\bra{\ell_{j,\alpha}}$. Thus the matrix elements $\langle j,g|r_{j,\alpha}\rangle$, $\langle j-1,e|r_{j,\alpha}\rangle$, $\langle\ell_{j,\alpha}|j,g\rangle$, and $\langle\ell_{j,\alpha}|j-1,e\rangle$ are all nonzero. 

\vspace{2mm}

Next, we note that a qubit-relaxation jump maps the upper state $\ket{n-1,e}$ into the lower state $\ket{n-1,g}$, giving
\begin{equation}
\begin{split}
\langle\ell_{n-1,-}|\sigma_-|r_{n,+}\rangle
={}&
\langle\ell_{n-1,-}|n-1,g\rangle\\
&\times\langle n-1,e|r_{n,+}\rangle
\neq0,
\end{split}
\end{equation}
and since $\gamma>0$, Eq. (\ref{cn_biorth}) gives
\begin{equation}
c_n \geq \gamma\left|\langle\ell_{n-1,-}|\sigma_-|r_{n,+}\rangle\right|^2>0.
\end{equation}
Thus every solution of Eq. (\ref{cross_rung_coalescence}) with $n\geq2$, $\Delta=0$, $g>0$, $\kappa>0$, $\gamma>0$, and $D_n,D_{n-1}<0$ has $c_n>0$ and produces a second-order Jordan block in $\mathbb{L}_{\rm pair}$ [Eq. (\ref{Lquot})]. The exact $t e^{\lambda t}$ term in the projected lower-rung dynamics in Eq. (\ref{polynomial_dynamics}) further proves that $\mathcal{L}|_{\mathfrak{X}_N}$ is non-diagonalizable for every $N\geq n$, since a diagonalizable finite-dimensional generator produces only sums of pure exponentials in such a projection, which does not apply at an EP. Appendix \ref{appA} gives the explicit transition amplitudes and the analytical expression for $c_n$.

\vspace{2mm}

The jump-induced nature of the cross-sector LEPs can be further revealed using the hybrid-Liouvillian formalism \cite{Minganti_2020,Chen_2021,Kumar_2021,Gupta_2024,Kopciuch_2025}, wherein $\mathcal{L}_{\zeta}=\mathcal{L}_0+\zeta\mathcal{J}$, with $0\leq\zeta\leq1$, interpolates between the unnormalized no-jump evolution ($\zeta=0$) and the unconditional GKSL evolution ($\zeta=1$). The cascade matrix in Eq. (\ref{cascade_matrix}) then becomes
\begin{equation}
\mathcal{L}_{\zeta}|_{\mathfrak{X}_n^{(0)}}
=
\begin{pmatrix}
0 & \zeta\mathcal{J}_{1\to 0} & 0 & \cdots & 0\\
0 & \mathcal{L}_0^{(1,1)} & \zeta\mathcal{J}_{2\to 1} & \cdots & 0\\
\vdots & \vdots & \ddots & \ddots & \vdots\\
0 & 0 & \cdots & \mathcal{L}_0^{(n-1,n-1)} & \zeta\mathcal{J}_{n\to n-1}\\
0 & 0 & 0 & \cdots & \mathcal{L}_0^{(n,n)}
\end{pmatrix}.
\label{hybrid_cascade}
\end{equation}
Clearly, the eigenvalues remain independent of $\zeta$ owing to the block-triangular structure. Our results for the two adjacent rungs are obtained simply by replacing $c_n$ with $\zeta c_n$ in Eqs. (\ref{polynomial_dynamics}) and (\ref{resonant_Jordan_rep}). Since $c_n>0$, the cross-sector LEP exists for any $\zeta>0$, whereas at $\zeta=0$ the coincident eigenoperators belong to distinct excitation sectors and are Hilbert-Schmidt orthogonal, corresponding to a diabolical degeneracy. Thus, quantum jumps convert this degeneracy into an exceptional degeneracy without changing the Liouvillian eigenvalues. In contrast, the inherited defects persist for all $0\leq\zeta\leq1$, since the defective diagonal blocks remain unchanged.

\subsection{Parameter window}\label{observability_sec}

\begin{table*}[t]
\caption{\justifying{Cross-sector coincidences at resonance ($\Delta=0$) for the coupling $g=\kappa\sqrt{y}/2$ specified by Eq. (\ref{explicit_g_solution}), with $n\geq2$, $\kappa>0$, and $r=\gamma/\kappa$. The final column refers only to the participating Hamiltonian rungs $n$ and $n-1$.}}
\label{table_1}
\begin{ruledtabular}
\begin{tabular}{cccc}
Rate ratio & Coupling parameter & Coincident Liouvillian eigenvalues
& HEP in participating rungs \\
\hline
$2<r<1+2\sqrt{n}$
& $0<y<1$
& $\lambda_{++}^{(n,n)}=\lambda_{--}^{(n-1,n-1)}$
& No \\[2pt]
$r=1+2\sqrt{n}$
& $y=1$
& $\lambda_{\alpha\beta}^{(n,n)}
   =\lambda_{--}^{(n-1,n-1)}=-\Gamma_n$
  for all $\alpha,\beta\in\{+,-\}$
& Yes, in rung $n$ \\[2pt]
$r>1+2\sqrt{n}$
& $y>1$
& $\lambda_{--}^{(n,n)}=\lambda_{--}^{(n-1,n-1)}$
& No
\end{tabular}
\end{ruledtabular}
\end{table*}

Let us now assess the existence of physically admissible parameters that can solve Eq. (\ref{cross_rung_coalescence}). For the coincidence in Eq. (\ref{cross_rung_coalescence}), both the square roots must be real, so the allowed coupling interval is
\begin{equation}
0\leq g\leq g_{\rm HEP}^{(n)}
=
\frac{|\kappa-\gamma|}{4\sqrt{n}},
\end{equation}
where the upper endpoint is the HEP of the $n$th rung. The cross-sector family of interest must lie strictly below this threshold, where both the participating no-jump blocks remain diagonalizable. On this interval, the quantity $F_n(g)=t_n+t_{n-1}$ decreases strictly for $g>0$, with endpoint values $F_n(0)=|\kappa-\gamma|$ and $F_n(g_{\rm HEP}^{(n)})= |\kappa-\gamma|/(2\sqrt{n})$, meaning that a unique solution with $0<g<g_{\rm HEP}^{(n)}$ exists precisely when
\begin{equation}
\frac{|\kappa-\gamma|}{2\sqrt{n}}
<
\kappa
<
|\kappa-\gamma|.
\label{strict_rate_condition}
\end{equation}
For $\gamma\leq\kappa$, the right inequality is impossible, so one must restrict to $\gamma>\kappa$ for this cross-sector coincidence. For $\gamma>\kappa$, the condition becomes
\begin{equation}
2\kappa<\gamma<(1+2\sqrt{n})\kappa,
\quad \quad n\geq2.
\label{physical_rate_window}
\end{equation}
Thus the coincidence $\lambda_{++}^{(n,n)}=\lambda_{--}^{(n-1,n-1)}$ requires the qubit to decay faster than the cavity, within the bounded ratio made explicit in Eq. (\ref{physical_rate_window}). To make the $g$ value explicit for the cross-sector LEP, we introduce the ratios $r=\gamma/\kappa$ and $y=4g^2/\kappa^2$. Using $t_{n-1}^2-t_n^2=4g^2$ together with $t_n+t_{n-1}=\kappa$ from Eq. (\ref{cross_rung_coalescence}), one finds
\begin{equation}
t_n=\frac{\kappa}{2}(1-y),
\quad \quad
t_{n-1}=\frac{\kappa}{2}(1+y).
\end{equation}
Substitution into the definition of $t_n$ in Eq. (\ref{Gamma_t_n}) then gives $(r-1)^2=1+(4n-2)y+y^2$. For a fixed $n$, choosing a loss-rate ratio
$2<r<1+2\sqrt{n}$
fixes the EP coupling $g/\kappa$ through Eq. (\ref{cross_rung_coalescence}). The unique solution in $0<g<g_{\rm HEP}^{(n)}$ is
$g=g_{\rm LEP}^{(n,n-1)}$, where
\begin{equation}
\begin{aligned}
&g_{\rm LEP}^{(n,n-1)}
=\frac{\kappa}{2}\sqrt{y},\\
&y=-(2n-1)+\sqrt{4n(n-1)+(r-1)^2},
\end{aligned}
\label{explicit_g_solution}
\end{equation}
with $0<y<1$. As an illustrative example, we take $n=2$ and $\gamma=3\kappa$, which gives
\begin{equation}
g^{(2,1)}_{\rm LEP}=\frac{\kappa}{2}\sqrt{2\sqrt3-3},
\label{n2_exact_LEP}
\end{equation}
with $t_2=(2-\sqrt3)\kappa$, $t_1=(\sqrt3-1)\kappa$, and coalesced eigenvalue $\lambda=-(1+\sqrt3)\kappa$. The example satisfies Eq. (\ref{cross_rung_coalescence}) and lies strictly within Eq. (\ref{physical_rate_window}), satisfying
\begin{equation}
0<g_{\rm LEP}^{(2,1)}<g_{\rm HEP}^{(2)}<g_{\rm HEP}^{(1)},
\end{equation}
showing that when the cross-sector LEP occurs, both the participating no-jump blocks, for the rungs $n=2$ and $n=1$, remain away from their respective HEPs. Moreover, for every solution in the range of Eq. (\ref{physical_rate_window}), one has
\begin{equation}
D_j=D_n-4(n-j)g^2<0,
\quad \quad
1\leq j\leq n,
\end{equation}
meaning that all no-jump Hamiltonian rungs in $\mathcal{H}_{\leq n}$ are diagonalizable, not only the participating pair. 

\vspace{2mm}

For the adjacent rungs $n=2$ and $n=3$, Fig. \ref{fig_spectrum} illustrates the spectral structure for $\gamma=3\kappa$, showing in panels (a) and (b) that the cross-sector coalescence $\lambda_{++}^{(3,3)}=\lambda_{--}^{(2,2)}$ at $g_{\rm LEP}^{(3,2)}$ occurs strictly below both the HEPs $g_{\rm HEP}^{(3)}$ and $g_{\rm HEP}^{(2)}$, where all participating eigenvalues remain purely real. Superconducting-circuit experiments have demonstrated microsecond resonator lifetime and tunable qubit-resonator coupling \cite{Renger_2026}, as well as parametrically induced qubit relaxation \cite{Wang_2021}. For the purpose of illustration, setting $\kappa=2.0\times 10^5~\mathrm{s}^{-1}$ and $\gamma=6.0\times 10^5~\mathrm{s}^{-1}$ (lifetimes $5.0~\mu\mathrm{s}$ and $1.67~\mu\mathrm{s}$) places the $n=2$ cross-sector LEP of Eq. (\ref{n2_exact_LEP}) at $g^{(2,1)}_{\rm LEP}/(2\pi)=10.84~\mathrm{kHz}$. At the cross-sector LEP, because $\mathcal{L}_0^{(n,n)}$ remains diagonalizable, the upper-rung block $\rho_n(t)$ evolves as a sum of decaying exponentials in the absence of population in higher rungs, while a polynomial-in-time Jordan transient \cite{Ashida_2020} can appear in the jump-populated lower rung $\rho_{n-1}(t)$. In particular, preparing the pure state 
\begin{equation}
 \rho(0)=\frac{R_n}{\operatorname{Tr}[R_n]}    \end{equation}in rung $n$ yields
\begin{equation}
\frac{\operatorname{Tr}[L_{n-1}^\dagger \rho_{n-1}(t)]}{\operatorname{Tr}[L_{n-1}]}=\frac{c_n t e^{\lambda t}}{\operatorname{Tr}[R_n]\operatorname{Tr}[L_{n-1}]},    
\end{equation}
in the rung $n-1$. Since $L_{n-1}/\operatorname{Tr}[L_{n-1}]$ is a rank-one projector supported in rung $n-1$, this expectation value can be obtained from the full density matrix without postselection. Although polynomial-exponential transients can also arise in classical decay cascades, the coincident decay modes identified here are associated with dissipatively dressed light-matter eigenstates whose decay rates are tunable through the coherent coupling $g$. Thus, the polynomial-exponential transient provides a direct signature of jump-induced non-diagonalizability in the present quantum system.

\vspace{2mm}

We conclude this discussion by carefully noting that the window in Eq. (\ref{physical_rate_window}) applies specifically to the coincidence $\lambda_{++}^{(n,n)}=\lambda_{--}^{(n-1,n-1)}$ with $D_n, D_{n-1} < 0$, and while we have focused on $2\kappa<\gamma<(1+2\sqrt{n})\kappa$, if $\kappa>0$ and $\gamma>(1+2\sqrt{n})\kappa$, the same algebraic root in Eq. (\ref{explicit_g_solution}) gives $y>1$ and instead realizes the distinct cross-sector coincidence $\lambda_{--}^{(n,n)}=\lambda_{--}^{(n-1,n-1)}$, still with $0<g<g_{\rm HEP}^{(n)}$. For this branch, the relevant quantum-jump matrix element is
\begin{equation}
\begin{aligned}
c_n^{(--)}
={}&
\kappa\left|\langle\ell_{n-1,-}|a|r_{n,-}\rangle\right|^2\\
&+
\gamma\left|\langle\ell_{n-1,-}|\sigma_-|r_{n,-}\rangle\right|^2>0,
\end{aligned}
\end{equation}
with the $\gamma$ term being strictly positive because both $\langle\ell_{n-1,-}|n-1,g\rangle$ and $\langle n-1,e|r_{n,-}\rangle$ can be shown to be nonzero for $g>0$. Hence, for $\gamma>(1+2\sqrt{n})\kappa$, the coincidence $\lambda_{--}^{(n,n)}=\lambda_{--}^{(n-1,n-1)}$ also produces a size-two Jordan block in $\mathbb{L}_{\rm pair}$ [Eq. (\ref{Lquot})], providing an alternate parameter window for realizing cross-sector LEPs. At $\gamma=(1+2\sqrt{n})\kappa$ and $g=\kappa/2$, the cross-sector coincidence meets the rung-$n$ inherited LEP. Since $t_n=0$ in this case, the upper-rung eigenvalue is no longer simple and the argument of Sec. \ref{EP_assuming_coalescence} does not apply. While we do not pursue this case further, for $\Delta=0$ and the coupling $g=\kappa\sqrt{y}/2$ in Eq. (\ref{explicit_g_solution}), Table \ref{table_1} lists the coalescing eigenvalues in the window $2\kappa<\gamma<(1+2\sqrt{n})\kappa$ of Eq. (\ref{physical_rate_window}), at $\gamma=(1+2\sqrt{n})\kappa$, and for $\gamma>(1+2\sqrt{n})\kappa$. 

\vspace{2mm}

More generally, additional cross-sector coincidences can also occur in other parameter regimes, such as at nonzero detuning or involving other spectral branches. We do not attempt an exhaustive parameter classification here, as our focus has been on establishing the core jump-induced physical mechanism, which is shared between all cross-sector LEPs, since the number-conserving nature of the no-jump dynamics of the Jaynes-Cummings model cannot produce Jordan blocks connecting distinct rungs. In other words, the cross-sector Jordan structure must originate from quantum jumps between rungs.

\section{Conclusions}\label{conc_sec}
In summary, we have uncovered a class of cross-sector LEPs in the dissipative Jaynes-Cummings model that arise solely due to quantum jumps between adjacent excitation sectors, even when the conditional no-jump Hamiltonian remains diagonalizable across the concerned excitation rungs. At resonance, we derived the exact coincidence condition and admissible dissipation window $2\kappa < \gamma < (1+2\sqrt{n})\kappa$ ($n \geq 2$) for the $\lambda_{++}^{(n,n)}=\lambda_{--}^{(n-1,n-1)}$ branch, obtaining a unique coupling lying below the no-jump EPs of all rungs up to $n$, while proving that the quantum-jump matrix element is strictly positive. Using the hybrid-Liouvillian formalism \cite{Minganti_2020}, we further argued from Eq. (\ref{hybrid_cascade}) that quantum jumps convert the selected diabolical points into LEPs without changing the Liouvillian eigenvalues. Because these singularities have no counterpart in the conditional no-jump dynamics within the participating sectors, they occur in the unconditional GKSL evolution and can provide postselection-free signatures of quantum jumps through polynomial-in-time transients. 

\vspace{2mm}

The inherited and cross-sector LEPs differ fundamentally in their dynamical meaning. At resonance ($\Delta=0$), the inherited LEP associated with rung $n$ occurs at $g=g_{\rm HEP}^{(n)}$. Below this value, all the eigenvalues of $\mathcal{L}_0^{(n,n)}$ are real, and the excitation exchange within the $n$th rung is overdamped. Above it, two of these eigenvalues form a complex-conjugate pair, and the excitation exchange becomes oscillatory. In contrast, the cross-sector LEPs in both open parameter regimes of Table \ref{table_1}
satisfy $0<g<g_{\rm HEP}^{(n)}<g_{\rm HEP}^{(n-1)}$. Both the participating rungs are therefore overdamped, with their within-rung Liouvillian eigenvalues remaining real on either side of the cross-sector LEP upon varying $g$ at resonance. Thus, these jump-induced LEPs are not associated with a transition to oscillatory dynamics. At the boundary $\gamma=(1+2\sqrt{n})\kappa$, the
cross-sector coincidence instead occurs at
$g=g_{\rm HEP}^{(n)}$ and meets the inherited LEP of the $n$th rung.

\vspace{2mm}

Notably, qubit relaxation faster than cavity photon loss is realizable in circuit-QED settings, e.g., \cite{Chakram_2021}, offering a possible setting for observing the cross-sector LEPs in the two open rate regimes of Table \ref{table_1}, provided the corresponding coupling $g=\kappa\sqrt{y}/2$ is achieved at $\Delta=0$. In practice, choosing an optimal operating point within these or related parameter regimes depends on the specific coupling and dissipation constraints of a given experimental platform. Looking ahead, this cross-sector mechanism can be extended naturally to broader excitation-conserving open quantum systems, opening avenues to explore the EP signatures due to quantum jumps across different excitation sectors in diverse quantum platforms. \\

\noindent
\textbf{Acknowledgments:} A.G. gratefully acknowledges inspiring discussions with Mishkat Bhattacharya, Miloslav Znojil, and Manas Mukherjee. A.M. acknowledges support from the QEC4QEA project, funded by the European High Performance Computing Joint Undertaking (EuroHPC JU, Grant No. 101194322) and the Polish NCBR (Grant No. DWM/EuroHPC/2023/429/2025). The authors have used GPT-Sol 6.2 for proofreading the manuscript, language edits, and for checking and adapting the mathematical derivations.  All the prompts were directed by the authors and they take full responsibility for the validity of the results.

\appendix

\begin{widetext}

\section{Calculation of quantum-jump matrix element}\label{appA}

We evaluate the matrix elements entering Eq. (\ref{cn_biorth}). Throughout this appendix, we assume $\Delta=0$, $g>0$, and $D_j<0$, and define
\begin{equation}
d=\frac{\kappa-\gamma}{2},
\quad \quad
t_j=\sqrt{d^2-4jg^2}.
\end{equation}
The effective Hamiltonian in the $j$th rung is
\begin{equation}
H_{\rm eff}^{(j)}
=
\begin{pmatrix}
j\omega_c-\dfrac{i}{2}j\kappa
&
g\sqrt{j}\\[6pt]
g\sqrt{j}
&
(j-1)\omega_c+\omega_q
-\dfrac{i}{2}\bigl[(j-1)\kappa+\gamma\bigr]
\end{pmatrix},
\end{equation}
with the eigenvalues
\begin{equation}
\varepsilon_{j,\pm}
=
\frac{(2j-1)\omega_c+\omega_q}{2}
-\frac{i}{4}\bigl[(2j-1)\kappa+\gamma\bigr]
\pm\frac{i}{2}t_j.
\end{equation}
We introduce the notations $x_{j,\pm} = \frac{d\pm t_j}{2g\sqrt{j}}$ and $\mathcal{M}_{j,\pm}=1-x_{j,\pm}^2$, with which, a biorthonormal choice of right and left eigenvectors is
\begin{equation}
\ket{r_{j,\pm}}
=
\frac{1}{\sqrt{\mathcal{M}_{j,\pm}}}
\left(
\ket{j,g}
+i x_{j,\pm}\ket{j-1,e}
\right), \quad \quad \bra{\ell_{j,\pm}}
=
\frac{1}{\sqrt{\mathcal{M}_{j,\pm}}}
\left(
\bra{j,g}
+i x_{j,\pm}\bra{j-1,e}
\right).
\end{equation}
The Hamiltonian block is complex symmetric, so the left eigenrow has the transpose coefficients of the right eigenvector, instead of their complex conjugates. The ket $\ket{\ell_{j,\pm}}$ is the Hermitian adjoint of this left eigenrow. For each branch, the same choice of $\sqrt{\mathcal{M}_{j,\pm}}$ is used in the right eigenvector and its dual left eigenrow. The factors $\mathcal{M}_{j,\pm}$ can be negative, so these square roots can be complex. Since $x_{j,+}x_{j,-}=1$, the vectors obey
\begin{equation}
\langle\ell_{j,\alpha}|r_{j,\beta}\rangle
=
\delta_{\alpha\beta}.
\end{equation}
For $g>0$, the factors $\mathcal{M}_{j,\pm}$ vanish only at the corresponding HEP and are nonzero in the regime considered here.

\vspace{2mm}

For the coincidence in Eq. (\ref{cross_rung_coalescence}), the relevant right and left Liouvillian eigenoperators are
\begin{equation}
R_n=\ket{r_{n,+}}\bra{r_{n,+}},
\quad \quad
L_{n-1}=\ket{\ell_{n-1,-}}\bra{\ell_{n-1,-}}.
\end{equation}
We first calculate the qubit-relaxation amplitude. Since
\begin{equation}
\sigma_-\ket{r_{n,+}}
=
\frac{i x_{n,+}}{\sqrt{\mathcal{M}_{n,+}}}
\ket{n-1,g},
\end{equation}
we obtain
\begin{equation}
\langle\ell_{n-1,-}|\sigma_-|r_{n,+}\rangle
=
\frac{i}
{\sqrt{\mathcal{M}_{n,+}}\sqrt{\mathcal{M}_{n-1,-}}}
\frac{d+t_n}{2g\sqrt{n}} \quad \implies \quad \left|
\langle\ell_{n-1,-}|\sigma_-|r_{n,+}\rangle
\right|^2
=
\frac{(d+t_n)^2}
{4g^2n\left|\mathcal{M}_{n,+}\mathcal{M}_{n-1,-}\right|}.
\label{sigma_biorth_app}
\end{equation}
For the cavity-loss amplitude, we use
\begin{equation}
a\ket{r_{n,+}}
=
\frac{1}{\sqrt{\mathcal{M}_{n,+}}}
\left[
\sqrt{n} \ket{n-1,g}
+i x_{n,+}\sqrt{n-1}\ket{n-2,e}
\right].
\end{equation}
It then follows that
\begin{equation}
\langle\ell_{n-1,-}|a|r_{n,+}\rangle
=
\frac{1}
{\sqrt{\mathcal{M}_{n,+}}\sqrt{\mathcal{M}_{n-1,-}}}
\left[
\sqrt{n}
-
\frac{(d-t_{n-1})(d+t_n)}
{4g^2\sqrt{n}}
\right],
\end{equation}
and using $4g^2n=d^2-t_n^2$, the expression in brackets simplifies to
\begin{equation}
\sqrt{n}
-
\frac{(d-t_{n-1})(d+t_n)}
{4g^2\sqrt{n}}
=
\frac{(d+t_n)(t_{n-1}-t_n)}
{4g^2\sqrt{n}}.
\end{equation}
Hence
\begin{equation}
\left|
\langle\ell_{n-1,-}|a|r_{n,+}\rangle
\right|^2
=
\frac{(d+t_n)^2(t_{n-1}-t_n)^2}
{16g^4n\left|\mathcal{M}_{n,+}\mathcal{M}_{n-1,-}\right|}.
\label{a_biorth}
\end{equation}
Substituting Eqs. (\ref{sigma_biorth_app}) and (\ref{a_biorth}) into Eq. (\ref{cn_biorth}) gives
\begin{equation}
c_n
=
\frac{(d+t_n)^2}
{16g^4n\left|\mathcal{M}_{n,+}\mathcal{M}_{n-1,-}\right|}
\left[
\kappa(t_{n-1}-t_n)^2+4\gamma g^2
\right].
\label{cn_expanded_biorth}
\end{equation}
Eq. (\ref{cn_expanded_biorth}) gives the explicit value of the jump matrix element $c_n$ with the right and left eigenvectors normalized as specified above. For the solutions in Eqs. (\ref{physical_rate_window}) and (\ref{explicit_g_solution}), $g>0$ and $\gamma>0$, while all normalization factors in Eq. (\ref{cn_expanded_biorth}) are finite and nonzero. Moreover, $t_n<|d|$ for $g>0$, so $d+t_n\neq0$. Eq. (\ref{cn_expanded_biorth}) therefore confirms explicitly the strict positivity of $c_n$ established from Eq. (\ref{cn_biorth}).

\end{widetext}

\end{document}